%% file: paper.tex
\pdfoutput=1
\documentclass[11pt,letterpaper]{article}
\usepackage[margin=1in]{geometry}
\input{preamble}
\usepackage[numbers,sort&compress]{natbib}
\numberwithin{equation}{section}
\title{Weighted $k$-Server Beyond Uniform Metrics}
\author{Sajad Faghfoor Maghrebi\\
  {\small University of Toronto}\\
  {\small\texttt{smaghrebi@cs.toronto.edu}}
  \and Felix Zhang\\
  {\small University of Toronto}\\
  {\small\texttt{felixfzhang@cs.toronto.edu}}}
\date{}
\hypersetup{pdftitle={Weighted k-Server Beyond Uniform Metrics},
  pdfauthor={Sajad Faghfoor Maghrebi and Felix Zhang}}
\begin{document}
\maketitle
\begin{abstract}
In the weighted $k$-server problem, an online algorithm covers each requested point with
one of $k$ servers, and a move costs the server's weight times the distance
travelled. The central question is whether the competitive ratio can depend
on $k$ alone. For two servers, a constant ratio was known. We give a deterministic
algorithm for three servers with ratio below $2^{102}$ for all positive weights.
For $k-1$ unit servers and one server of weight $W\ge1$, we obtain a deterministic
ratio of $2^{k^2/2+O(k\log k)}$. Both bounds hold on every metric space, with no additive constant.\footnote{Lean proofs of all three main theorems:
\url{https://github.com/sfmqrb/lean-verifications-weighted-k-server}.}

For $k\ge2$ and arbitrary weights, we show that it suffices to compete against the offline
optimum plus the minimum cost of serving the requests with $k-1$ freely placed
copies of the lightest server. We remove this extra term by splicing offline
solutions. For three servers, we splice pairs with the two lightest weights.
If at each request fewer than one eighth of the pairs miss it, we can place
and move a new pair to serve all requests for at most $14$ times their total
cost. The threshold is sharp for a bound uniform in the weights, even on the line.
\end{abstract}

\section{Introduction}\label{sec:intro}
Let $a,b,c$ be at pairwise distance one. Servers of weights $1$ and $W>1$ start at $a$ and $c$,
respectively. Requests alternate between $b$ and $a$, starting at $b$. If the heavy server never
serves, the light pays one per request. Otherwise the heavy pays at least $W$. Moving it to
$b$ first attains this bound. The algorithm must choose before it knows the sequence length.

In the \emph{weighted $k$-server problem} \cite{New91,FR94}, each request names a point
in a metric space, and one of the $k$ servers must cover it before the next request arrives.
Moving server $i$ a distance $d$ costs $w_i d$. We compare the total cost with
$\OPT(O,\sigma)$, the minimum cost of serving the sequence $\sigma$ from the same
initial configuration $O$ with advance knowledge of all requests.
The central question is whether the competitive ratio can depend on $k$ alone,
independently of the weights and the metric; see Fiat and Ricklin \cite{FR94}
and Borodin and Pankratov \cite[Ch.~8]{BP}.

\paragraph{From two servers to three.}
Even for two servers, the metric matters. The optimal deterministic ratio over all
weights is $5$ on uniform metrics, where all nonzero distances are equal \cite{CS04}. On the line, any such ratio is at
least $6+\sqrt{17}$ \cite[Thm.~2]{KT04}. On arbitrary metrics, Sitters, Stougie and
de Paepe \cite{SSdP03} and Sitters and Stougie \cite{SS06} obtained a constant
ratio for generalized two-server, which includes weighted two-server. Sitters
later proved that the generalized work function algorithm is competitive \cite{Sit14}.
We obtain a constant ratio for three servers with arbitrary weights.

\begin{theorem}\label{thm:three}
For all $0<w_1\le w_2\le w_3$, weighted $3$-server has a deterministic online algorithm $\mathrm{ALG}$ on
every metric space, finite or infinite, with a universal ratio $R<2^{102}$. For every
initial configuration $O$ and finite request sequence $\sigma$, it satisfies
$\mathrm{ALG}(O,\sigma)\le R\OPT(O,\sigma)$.
\end{theorem}

The usual definition allows an additive constant. Our bound is \emph{strict}, with no such
term to accumulate when we restart on segments whose optima can be arbitrarily small.

\paragraph{One heavy server.}
With equal weights, we recover the classical $k$-server problem \cite{MMS90},
for which the work function algorithm is $k$-competitive on every metric \cite{CKZ26}.
On uniform metrics, the optimal deterministic ratio for unrestricted weights grows
doubly exponentially in $k$ \cite{FR94,BEK17,BEKN18}. Against an oblivious adversary,
the randomized upper bound on these metrics improved from $2^{O(k^2)}$ \cite{BMC26}
to $20^k$ \cite{Hwa26}, and the corresponding lower bound is $2^{\Omega(k)}$ \cite{AC21}.
For $k-1$ unit servers and one arbitrarily heavy server, we obtain a deterministic
ratio of $2^{O(k^2)}$ on every metric.

\begin{theorem}\label{thm:oneheavy}
For every $k\ge1$ and $W\ge1$, weights $(1,\ldots,1,W)$ admit a deterministic strictly
$R_k$-competitive algorithm on every metric space, with
$\log_2 R_k\le k^2/2+4k\log_2(k+1)+14k$.
If the $k-1$ lighter weights lie in $[w,\psi w]$ for $w>0$, $\psi\ge1$ and the heaviest
is at least $w$, then the ratio $\psi R_k$ holds.
\end{theorem}

\paragraph{A reduction for general weights.}
Both algorithms use a relaxation of the competitive guarantee. We allow an extra
term measured by the cost of serving the same requests with one fewer server.
Write $\FL_j(\sigma)$ for the least cost of $j$ unit servers starting anywhere.
The initial positions of these servers may depend on the entire sequence.
The online algorithm still starts at $O$ and sees only the requests so far.
In the next theorem both constants must be uniform over the chosen family.

\begin{theorem}\label{thm:equiv}
Fix $k\ge2$ and a family of metric spaces with weight vectors $0<w_1\le\cdots\le w_k$.
On this family, a deterministic strictly competitive algorithm with ratio depending only on $k$ exists if and only if
some deterministic online algorithm $A$ satisfies, for every member of the family, every
initial configuration $O$ and every finite sequence $\sigma$,
\begin{equation}\label{eq:start}
 A(O,\sigma)\le c\bigl(\OPT(O,\sigma)+w_1\FL_{k-1}(\sigma)\bigr)
\end{equation}
with $c\ge1$ depending only on $k$. Such an $A$ yields the ratio
$\RSS(c,k!+1)$, defined in \cref{thm:SS}.
\end{theorem}

The extra term in~\eqref{eq:start} can be positive even when $\OPT$ is zero.
Place the $k$ servers at distinct points and request each point once.
The original servers can stand still, whereas $k-1$ servers cannot cover all those points
without moving, even with a free start. We remove the extra term by changing
the online algorithm. Establishing~\eqref{eq:start}
for general $k$ and arbitrary weights remains open.

\subsection*{Proof overview}
\paragraph{Removing the extra term.}
Fix a request sequence. For each possible final configuration, take a cheapest
offline solution that starts anywhere, serves the sequence and pays for a final move there.
Two final configurations are \emph{strictly independent} if moving between them
costs more than the sum of these two minima. A transformation of Sitters and
Stougie \cite{Sit04,SS06} lets us use such solutions to pay for the extra term:
for some fixed $m\ge2$, it suffices to bound that term by a constant times the
total cost of \emph{every} set of $m$ such solutions with pairwise strictly independent
endpoints. The algorithm never needs to find these solutions. It monitors the optimum
on the current segment and restarts when its proposed cost exceeds a multiple of
that optimum (\cref{thm:SS}).

\paragraph{Splicing trajectories.}
For each server in each of these solutions, link consecutive requests assigned to that server.
A chain of links is then a route for one server starting anywhere, and we want to cover
all requests with $k-1$ chains while paying for each link at most once.
In \cref{sec:splicing} we express this as a circulation problem, in which a violated cut
would single out $k$ requests that every solution assigns to $k$ distinct servers.
With $k!+1$ solutions, two must use the same permutation of the labels,
so each corresponding pair of servers meets at one of those requests.
The distance between their final configurations is then at most the sum of their costs,
contradicting independence.

With one heavy server we can ignore permutations of the unit servers. Of the $k$ selected
requests, only the one assigned to the heavy server matters, so $m=k+1$ suffices.
Using $k+1$ in place of $k!+1$ is key to the induction in \cref{sec:oneheavy},
since the factor $\RSS(c,m)/c$ grows exponentially in $m$.

\paragraph{Keeping the middle weight.}
For three servers, normalise the weights to $(1,W_2,W_3)$ with $1\le W_2\le W_3$.
We replace $\FL_2$ in~\eqref{eq:start} by the free-start cost of a pair of weights $1,W_2$.
Increasing the extra term relaxes the online guarantee but requires us to pay
for a more expensive pair when~splicing trajectories.

The new term can be much larger. Let $V=W_2$ and request $0,1,V+2,V+3$ in order on the line.
Two unit servers pay exactly $2$, whereas servers of weights $1,V$ pay exactly $1+V$.
To attain these costs, assign one server to $\{0,1\}$ and the other to $\{V+2,V+3\}$.
A server that serves points in both pairs travels at least $V+1$. Otherwise,
each server must travel at least one unit within its own pair.
The ratio of the two benchmarks can therefore be arbitrarily large.

\paragraph{From partial coverage to full coverage.}
We start with $21$ solutions with pairwise strictly independent endpoints.
The main case of \cref{lem:splice3} arises when nine of them agree on a time
served by the light server and on another time served by the same heavy label.
Any two of these solutions must then stay apart in the third coordinate. Otherwise,
each of the three corresponding pairs of servers would meet, possibly at different
times, ruling out independence. Dropping the third coordinate leaves nine pairs, at most one
of which misses each request, and we reduce the retained heavy weight to $W_2$ if needed.

The missing pair can change at each request. We build one pair that serves them all by
tracking where the heavy servers concentrate and sending the light server to the remaining
requests. Nine pairs suffice since $1/9<1/8$ (\cref{thm:WS}). At $1/8$, no uniform
bound holds even over four-point subsets of the line (\cref{prop:sharpWS}). If no such nine
solutions exist, we split the requests between the servers so that each move costs at most
the total cost of the $21$ solutions over the same interval.

\paragraph{Serving from the prescribed start.}
It remains to satisfy this relaxed guarantee online.
Suppose the optimum costs at most $B$. In any solution within this budget,
each heavy server stays in the ball about its start of radius $B$ divided by
its weight, so the light server must serve every request outside both balls.
We call these requests \emph{anchors}. Between anchors, the algorithm must
decide when a detour by the light server is worth the saving on heavy moves. We encode this choice by a bit and solve the
resulting problem using two-coordinate algorithms in \cref{sec:bypass}.
In \cref{sec:anchored} we combine this strategy with algorithms that use a fixed
pair of servers, and doubling removes the need to know $B$.

\input{phase}
\input{flow}
\input{weighted}
\input{outer}
\input{bypass}
\input{anchors}

\section{Open questions}
For $k\ge4$, is there a deterministic online algorithm satisfying~\eqref{eq:start}
for arbitrary weights? A natural first case is $(1,1,W,W)$ with $W\ge1$.
For one heavy server, can we obtain a deterministic ratio of $k^{O(k)}$ on arbitrary
metrics, as on uniform metrics \cite{FR94}? For three servers, how much can
randomization improve the bound against an oblivious adversary, which fixes the
requests before seeing the algorithm's random choices \cite{BBKTW94}?

\section*{Acknowledgements}
We are deeply grateful to Allan Borodin for his generous advice and encouragement,
and for his invaluable guidance on the direction of this work.

\textbf{AI use.} The authors used Claude (Anthropic) for the original constructions and proofs
and for drafting the manuscript, and GPT (OpenAI) for several arguments and simplifications
and for formalizing the three main theorems in Lean~4.

\footnotesize
\setlength{\bibsep}{2.2pt plus .2pt minus .25pt}
\hypersetup{urlcolor=blue!35!black}
\bibliographystyle{abbrvnat}
\bibliography{refs}
\end{document}

%% file: preamble.tex
\usepackage[T1]{fontenc}
\usepackage[utf8]{inputenc}
\usepackage{lmodern}
\usepackage{amsmath,amssymb,amsthm,mathtools}
\usepackage{booktabs,array}
\usepackage{xcolor}
\usepackage{microtype}
\usepackage[colorlinks=true,linkcolor=blue!50!black,citecolor=green!35!black,urlcolor=blue!50!black]{hyperref}
\usepackage[capitalise,nameinlink]{cleveref}\crefname{figure}{Figure}{Figures}

\usepackage{aliascnt}
\newcommand{\sharedthm}[2]{\newaliascnt{#1}{theorem}\newtheorem{#1}[#1]{#2}\aliascntresetthe{#1}\crefname{#1}{#2}{#2s}\Crefname{#1}{#2}{#2s}}
\theoremstyle{plain}
\newtheorem{theorem}{Theorem}[section]
\sharedthm{lemma}{Lemma}
\sharedthm{corollary}{Corollary}
\sharedthm{proposition}{Proposition}
\sharedthm{claim}{Claim}
\theoremstyle{definition}
\sharedthm{definition}{Definition}
\theoremstyle{remark}
\sharedthm{remark}{Remark}

\newcommand{\OPT}{\mathrm{OPT}}
\newcommand{\FL}{\mathrm{FL}}
\newcommand{\FS}{\mathrm{FS}}

\newcommand{\len}{\mathrm{len}}
\newcommand{\cost}{\mathrm{cost}}
\newcommand{\Online}{\mathrm{Online}}
\newcommand{\fw}{\widehat{\omega}}
\newcommand{\RSS}{R_{\mathrm{SS}}}

\newcommand{\Tsys}{\mathcal{T}}
\newcommand{\Psys}{\mathcal{P}}

\newcommand{\Ball}{\bar B}
\newcommand{\Bal}{\textnormal{\textsc{Balance}}}

%% file: phase.tex
\section{From a start-up bound to a competitive algorithm}\label{sec:prelim}

Following Borodin, Linial and Saks \cite[\S8]{BLS92}, we view server configurations
as states, and we allow weighted movement costs and restrictions on which servers
may serve a request.

\paragraph{Model.}
A state moves in a nonempty metric space at cost equal to distance, and a request specifies a nonempty set of states.
Starting at $C_0=O$, a solution to $\sigma=\sigma_1\cdots\sigma_n$ chooses $C_t$ serving $\sigma_t$
at each time $t$, at total cost $\sum_{t=1}^n d(C_{t-1},C_t)$. Online choices use only the prefix so far.
Write $\OPT(O,\sigma)$ for the least cost. A \emph{free start} permits any $C_0$.
Adding a final move to $s$ gives the work function $\omega_{O;\sigma}(s)$
\cite[\S10.7]{BEY98} and its free-start analogue $\fw_\sigma(s)$.
States $s,s'$ are \emph{strictly $\sigma$-independent} if $d(s,s')>\fw_\sigma(s)+\fw_\sigma(s')$.

In a \emph{product system}, states are finite tuples with the sum metric, and a request lists finite sets
$R^i$ in the respective coordinates, not all empty. A state $C$ serves it if $C(i)\in R^i$ for some $i$.
For weighted servers, all $R^i$ contain just the requested point and $d_w(C,C')=\sum_i w_i d(C(i),C'(i))$.
Assign each time to one serving coordinate. By shortcutting we may move it only at assigned times
and on the terminal move, starting at its first assignment if free (at its endpoint if idle).
Thus all minima exist, even on infinite spaces, by finitely many choices of assignments and serving points.

\begin{lemma}[Separation]\label{lem:sep}
Optimal free-start product solutions ending in strictly independent states are \emph{separated}
in some coordinate, meaning they never coincide there at the same time.
\end{lemma}
\begin{proof}
Otherwise, the two solutions meet in every coordinate. In each coordinate, bound the endpoint distance
by both paths' travel after a meeting. Summing contradicts strict independence.
\end{proof}

Write $\FL_j$ for the free-start cost with $j$ unit servers and $\FS_V$ for that with weights $1,V$.
Restricting a path to successive segments shows that free-start costs are superadditive.
For a subsequence $\tau'$ of $\tau$, shortcutting gives
\begin{equation}\label{eq:sub}
\FL_1(\tau')\le\FL_1(\tau)=\sum_{i<|\tau|}d(\tau_i,\tau_{i+1}).
\end{equation}

\paragraph{The transformation.}
We adapt the endpoint version \cite[Def.~9, Thm.~11]{Sit04} of the Sitters--Stougie
transformation \cite{SS06}, replacing $\ge$ by $>$ so equality means dependence.
Assume all minima above exist. For each $O,\sigma$, assume a finite set $Y$ contains, for each
endpoint $s$, a last service state of some optimal path from $O$ to $s$ (use $Y=\{O\}$ on empty input).
Products satisfy this by shortcutting. In the bound below, the algorithm
must satisfy the inequality for every independent tuple, so on a sequence with
no such tuple the hypothesis gives no direct bound for that sequence.
\begin{theorem}[Sitters and Stougie, strict form]\label{thm:SS}
For a class of request sequences closed under consecutive segments, suppose a deterministic online algorithm $A$ satisfies
\begin{equation}\label{eq:SS}
 A(O,\sigma)\le c\Bigl(\OPT(O,\sigma)+\sum_{i=1}^m\fw_\sigma(s_i)\Bigr)
\end{equation}
for every start $O$, every sequence $\sigma$ in the class and every $m$ pairwise strictly $\sigma$-independent states, where
$m\ge2$ and $c\ge1$. Then $\Online(A)$ below is strictly competitive with ratio
\[
 \RSS(c,m)=25(m+1)^2\left(\frac{2(m+1)}{m-1}\right)^{m-1}\left(2+\tfrac54 c\right)
 <185(m+1)^2\,2^{m-1}\left(2+\tfrac54 c\right).
\]
\end{theorem}
\begin{proof}
Set $\lambda=1/[5(m+1)]$, $\alpha=\tfrac12-5\lambda$, $\beta=2\lambda$ and
$\gamma=c(1-\lambda)/(1-2\lambda)$.
From each phase start $a$, follow a fresh copy of $A$ until its cost, including its proposed move,
exceeds $\gamma P$, where $P=\OPT(a,\tau)$ for the phase prefix $\tau$ including the new request.
Refuse that move, and from the current state $b$ jump instead to a minimiser $a'$ of
$g(s)+\lambda d(b,s)$, where $g$ is the work function from the original $O$ on the entire input so far.
Start the next phase at $a'$, breaking ties deterministically.

For each $s$, a last service state $z$ as above satisfies $g(s)=g(z)+d(z,s)$ by shortcutting.
Replacing $s$ by $z$ saves at least $(1-\lambda)d(z,s)$ in the objective, so a minimiser exists
and serves the new request. By minimality and the triangle inequality,
$g(a')\le g(t)+\lambda d(a',t)$ for every $t$. Thus the work function $f$ before each phase
satisfies $f(a)\le f(t)+\lambda d(a,t)$, also true initially for $f=d(O,\cdot)$.

\emph{Potential.} Over each phase ending in a refusal, the potential grows
by at least a fixed fraction of the phase optimum. It never exceeds the
optimum for the full prefix, so we can bound the sum of these phase optima.
For a tuple $x$ put $G_1(f,x)=f(x_1)$ and
\[
 G_i(f,x)=f(x_i)-\min_{h<i}\{f(x_h)+\beta d(x_h,x_i)\}\quad(i>1),\qquad
 F_r(f,x)=\sum_{i=1}^r\alpha^{i-1}G_i(f,x).
\]
Put $\Delta_i=g(x_i)-f(y_i)$, $d_i=d(x_i,y_i)$, $h_i=\Delta_i-\beta d_i$ and
$v_i=\Delta_i+\beta d_i$. We claim
\begin{equation}\label{eq:phasecomp}
 d_i\le5\Delta_i\ \text{for all }i\quad\Longrightarrow\quad
 F_r(g,x)-F_r(f,y)\ge\alpha^{r-1}\sum_{i\le r}h_i .
\end{equation}
Indeed, $h_i\ge\alpha(h_i+v_i)\ge0$ since $5\beta=1-2\alpha$.
For $r=1$ use $\Delta_1\ge h_1$. For $r>1$ the old minimiser gives
$G_r(g,x)-G_r(f,y)\ge h_r-\sum_{i<r}v_i$, since each $v_i\ge0$.
Induction now gives \eqref{eq:phasecomp}, using $h_i-\alpha v_i\ge\alpha h_i$ for $i<r$.

Hence $\Phi(g)=\min_x F_m(g,x)$ exists. With both functions equal to $g$, replace every entry by
its last service state to restrict to a finite set. In a minimiser $x$,
$|g(x_p)-g(x_q)|\le d(x_p,x_q)/5$, since otherwise replacing the higher entry by the lower one
strictly improves the value by \eqref{eq:phasecomp}.

\emph{Gain at a refusal.} Split optimal paths to the $x_i$ at the start of the phase, at states $z_i$.
Then $u_i=g(x_i)-f(z_i)$ is the suffix cost, at least $d(z_i,x_i)$ and $\fw_\tau(x_i)$,
and $P\le d(a,z_i)+u_i$. We show $\Phi(g)-\Phi(f)\ge\lambda\alpha^{m-1}P$.
If the entries are strictly $\tau$-independent, \eqref{eq:SS} applied to the copy
\emph{including} the refused move gives $\gamma P<c(P+\sum_i u_i)$.
Take $y_i=z_i$ in \eqref{eq:phasecomp}. Since $h_i\ge(1-\beta)u_i$ and
$(1-\beta)(\gamma/c-1)=\lambda$, this suffices.

Otherwise choose $p\ne q$ with $u_p\ge u_q$ and $d(x_p,x_q)\le u_p+u_q\le2u_p$.
Take $y_i=z_i$ except $y_q=z_p$. Then $\Delta_q\ge3u_p/5$ and $d_q\le3u_p$,
so \eqref{eq:phasecomp} still applies with $h_q\ge0$.
Shorten $y$ to a tuple $v$ of length $m-1$ with $F_{m-1}(f,v)\le F_m(f,y)$ as follows.
At the later duplicate $j$, $G_j\ge0$. If the weighted tail $\sum_{i>j}\alpha^{i-1}G_i$ is nonpositive,
delete that duplicate, multiplying the tail by $1/\alpha$ without changing its $G_i$.
Otherwise, fill positions $j$ through $m-1$ with a prefix entry minimising $f$, making those terms zero.
Append $a$ to $v$. The minimum in the last term is attained at some $z_\ell$, $\ell\ne q$,
so $G_m\le-\lambda d(a,z_\ell)$ by the phase-start inequality. Together with
$h_\ell\ge(1-\beta)u_\ell\ge\lambda u_\ell$, this proves the gain, including equality cases.

\emph{Accounting.} Initially $\Phi=0$ by the finite restriction, and repeating an optimal endpoint
shows $\Phi\le D=\OPT(O,\sigma)$ at any prefix. Hence the sum of $P$ over refused phases is
at most $D/(\lambda\alpha^{m-1})$. For each such phase,
\[
 g(a')+\lambda d(b,a')\le g(b)\le f(a)+(2+\gamma)P
\]
by serving the phase optimally, returning to $a$, and moving to $b$. The work terms telescope from zero. The accepted moves in this phase cost at most $\gamma P$ by monotonicity of the phase optimum.
For the possibly empty last phase with start $a$ and previous work function $f$, a full optimal endpoint $e$
gives $d(O,a)\le f(a)\le f(e)+\lambda d(a,e)\le D+\lambda(D+d(O,a))$.
The last phase thus costs at most $\gamma(D+d(O,a))\le 2cD/(1-2\lambda)$.
With $X=\lambda^{-2}\alpha^{1-m}$, the total cost is at most
\[
 \left[(2+\gamma(1+\lambda))X+2c/(1-2\lambda)\right]D
 \le (2+\tfrac54c)XD,
\]
since $\lambda\le1/15$ and $X\ge225$. Substitution and $25e^2<185$ give the result.
\end{proof}

\begin{remark}[Revealed points]\label{lem:revealed}
When each $R^i$ is empty or a singleton, order revealed points in each coordinate by first appearance,
initial point first. If $A$ uses only those points and their distances, so does $\Online(A)$,
breaking ties lexicographically in this order. Indeed, by shortcutting, all tests and minimisations above use only
revealed data, and each new phase starts at revealed points.
\end{remark}

For doubling, assume $\OPT(O,\tau)$ is attained for every start and admissible segment.
\begin{lemma}[Doubling]\label{lem:doubling}
Suppose that for each $O$ and $B>0$ an online procedure costs at most $aB+b\beta(\tau)$ when
$\OPT(O,\tau)\le B$, where $a,b\ge0$ and $\beta$ is nonnegative and superadditive.
Then on a segment-closed class one obtains cost at most $8a\OPT(O,\sigma)+2b\beta(\sigma)$.
\end{lemma}
\begin{proof}
Start with $B=0$, staying at $O$. If adding $x$ to the current phase would exceed its optimum
budget, return to $O$, set $B=\max\{2B,\OPT(O,x)\}$ and start a fresh procedure with $x$.
Each return costs at most the phase cost. The budgets sum to at most twice the last, which is at most
$2\OPT(O,\sigma)$ since every segment costs at most the full optimum from $O$ by shortcutting.
Summing over phases gives the bound.
\end{proof}

We adapt the \textsc{Min} operator of Fiat, Rabani and Ravid \cite[\S3]{FRR94} to allow permanent failure.
\begin{lemma}[Combining candidates]\label{lem:combiner}
Given $N\ge1$ online candidates starting at $O$, each valid until it declares permanent failure,
one can serve while any survives, at cost at most $8N c^*$ on any prefix with a survivor of cost $c^*$.
\end{lemma}
\begin{proof}
Simulate all candidates. After each request, let $m$ be the least cumulative cost among survivors,
and stop if none survives. While $m=0$, stay at $O$, since a zero-cost candidate serves there.
Otherwise let $L$ be the least power of two at least $m$, allowing negative exponents.
Both $m$ and $L$ are nondecreasing. Follow the current candidate while alive with cost at most $L$,
switching when necessary to the first such candidate and moving directly to its state.
At each fixed scale $L$, a candidate is used in at most one run, since failure or exceeding $L$
excludes it for that scale. Charging moves via $O$ at run boundaries, each run costs at most
$2L$ including return. The distinct scales sum to less than twice the largest, which is below
$2c^*$. This gives the bound, also immediate if no positive scale is used.
\end{proof}

%% file: flow.tex
\section{Splicing by a circulation}\label{sec:splicing}

Throughout this section let $0<w_1\le\cdots\le w_k$.
A free-start unit server can follow any increasing list of request times. We will cover all times by
$k-1$ such lists, paying for each link from a different piece of the given solutions. The same proof
works when some server labels are interchangeable.

\paragraph{Forgetting labels.}
Let $\Gamma$ be any group of weight-preserving permutations of the $k$ labels, possibly trivial.
Replace each configuration $C$ by its orbit $[C]$, serving the same requests, with distance
$d_\Gamma([C],[D])=\min_{\pi\in\Gamma}d_w(C,\pi D)$. This is a metric since $\Gamma$ acts by
isometries (compose minimisers for the triangle inequality). Projection never increases cost.
Conversely, from any representative we can lift each successive orbit online by choosing a closest
representative, preserving cost exactly. Thus
\[
 \OPT_\Gamma([O],\sigma)=\OPT(O,\sigma),\qquad
 \omega^\Gamma_{[O];\sigma}([s])=\min_{\pi\in\Gamma}\omega_{O;\sigma}(\pi s),\qquad
 \fw^\Gamma_\sigma([s])=\fw_\sigma(s).
\]
For the last identity, relabel a whole free-start lift to end at $s$. These minima are attained.
By laziness before the terminal move, the work function from $O$ needs only predecessors whose points
belong to the union of all initial and requested points. This finite set of orbits suffices for
\cref{thm:SS}, even on an infinite space. No label has to retain its own initial point.

\begin{lemma}\label{lem:flow}
Let $k\ge2$ and $m=k!/|\Gamma|+1$. For any $m$ pairwise strictly $\sigma$-independent orbits $s_a$,
\[
 w_1\FL_{k-1}(\sigma)\le\sum_{a=1}^m\fw^\Gamma_\sigma(s_a).
\]
\end{lemma}
\begin{proof}
Take optimal free-start lifts ending in representatives of the $s_a$. In each lift, assign every
request to one serving label, and link consecutive times $i<j$ assigned to the same label, with length
$d(\sigma_i,\sigma_j)$. By shortcutting each label separately, $w_1$ times the sum of link lengths
is at most the~right-hand side.

Let $n=|\sigma|>0$, the empty case being immediate. For each time $t$ add a path
$s\to a_t\to b_t\to z$ of capacity $n+k$, with lower bound one on $a_t\to b_t$.
Each link $i\to j$ contributes its own arc $b_i\to a_j$ of capacity one, keeping parallel copies.
Add $z\to s$ of capacity $k-1$. All other lower bounds are zero. An integral circulation, after
removing $z\to s$, decomposes into at most $k-1$ paths from $s$ to $z$ since the remaining graph is
acyclic. They cover every time in chronological order and use each link at most once. A free-start
unit server on each path therefore proves the claim.

It suffices that for every vertex set $U$ the lower bounds leaving $U$ sum to at most the capacity
entering $U$. Indeed, subtract the lower bounds from capacities, add a new source with unit arcs to
all $b_t$ and a new sink with unit arcs from all $a_t$. A cut with $U$ on the sink side among old
vertices has capacity $n$ plus the entering capacity minus the leaving lower bound in the original
network. The integral max-flow min-cut theorem \cite[\S1]{FF58} then gives a flow of value $n$, and restoring the lower bounds
after removing the new arcs gives a circulation.

Suppose the inequality fails. Select times with $a_t\in U$ and $b_t\notin U$. Their number $h>0$
is the leaving lower bound. No large arc can enter, so $s\in U$, $z\notin U$ and $h\ge k$.
Between consecutive selected times $i,j$ on a label's chain, the path from $b_i\notin U$ to
$a_j\in U$ must enter by a link, since no middle arc enters. Thus each lift supplies
at least $h-k$ distinct entering links. If $h>k$, just two
lifts give entering capacity at least $k-1+2(h-k)\ge h$.

Hence $h=k$ and no link enters. In each lift, each label then serves at most one selected time,
so the labels assigned to the selected times form a permutation. The action of $\Gamma$ on these
permutations is free, so there are $k!/|\Gamma|$ assignment orbits. With
$k!/|\Gamma|+1$ lifts, two have equivalent assignments.
Relabel one so that their assignments agree there.
Each corresponding pair of labels now meets at some time. By \cref{lem:sep}, the distance of the
final representatives is at most their combined cost. The orbit distance is no larger, contradicting
strict independence.
\end{proof}

The count is sharp. Request $k$ distinct points once each. Permuting the $k$ stationary servers
on them yields $k!/|\Gamma|$ distinct orbits of zero free-start cost, whereas $\FL_{k-1}>0$.

\paragraph{Proof of \cref{thm:equiv}.}\label{sec:equivproof}
A strictly competitive algorithm satisfies~\eqref{eq:start} immediately. Conversely, start the
given algorithm from a fixed representative of the initial orbit and project its moves.
By \cref{lem:flow}, the projected algorithm satisfies~\eqref{eq:SS}. Apply \cref{thm:SS} in the
orbit metric and lift the resulting algorithm. Its ratio is $\RSS(c,k!/|\Gamma|+1)$, which gives
the stated bound for the trivial group. \hfill$\square$

\subsection{One heavy server}\label{sec:oneheavy}
We first assume an upper bound on the optimum. If the initial positions split
into distant groups, each request identifies the group that must serve it.
Otherwise we can bound the cost of the light servers alone by comparing
their prescribed starts with a free start.

\begin{proof}[Proof of \cref{thm:oneheavy}]
Write $\ell=k-1$. Permuting the $\ell$ unit servers lets us take $m=\ell+2$ for $k\ge2$.
We prove the theorem with $R_k=U_{k-1}$ for the increasing sequence of ratios
\[
 U_0=1,\qquad U_\ell=\RSS\bigl(8\ell(2\ell+1)U_{\ell-1},\,\ell+2\bigr)\quad(\ell\ge1).
\]
For $k=1$, the single server follows the requests optimally. For $k\ge2$, assume the result for fewer servers, including $W=1$.

For budget $B$ with $\OPT(O,\sigma)\le B$, join servers whose initial points are at distance
at most $2B$. Route each request to the connected component of any server starting within $B$.
Every optimal serving server starts this close since its weight is at least one, and all such
servers lie in the same component. If there are several components, run the inductive algorithms
independently on their routed subsequences, taking $W=1$ in all-light components. Restricting the
optimum to each component and shortcutting shows that the local optima sum to at most $B$.
Hence the cost is at most $U_{\ell-1}B$.

Otherwise, keep the heavy server fixed and run the inductive unit-server algorithm on the $\ell$
lights. With a single component, the initial positions have diameter at most $2\ell B$, so every request lies within
$(2\ell+1)B$ of each light's start. For comparison, an offline solution sends each
light to its first assigned request in an optimal free-start solution and follows that
solution thereafter, while idle lights stay put. By induction, the online algorithm costs at most
$U_{\ell-1}\bigl(\ell(2\ell+1)B+\FL_\ell(\sigma)\bigr)$.

By \cref{lem:doubling}, this gives a start-up bound of at most
$U_{\ell-1}\bigl(8\ell(2\ell+1)\OPT+2\FL_\ell\bigr)$. Applying the orbit reduction above proves
the recurrence. Since $2+10\ell(2\ell+1)U_{\ell-1}\le32\ell^2U_{\ell-1}$,
\[
 U_\ell/U_{\ell-1}<185\cdot32\cdot2^{\ell+1}\ell^2(\ell+3)^2
 <2^{\ell+14}(\ell+2)^4 .
\]
Summing logarithms up to $\ell=k-1$ gives the claimed bound. Finally, rounding all light
weights down to $w$ can only decrease the optimum and changes each move's cost by a factor
of at most $\psi$. Scale by $1/w$ to apply the result.
\end{proof}

%% file: weighted.tex
\section{Weighted splicing}\label{sec:WS}

The circulation in \cref{sec:splicing} can assign any link to any unit server.
With unequal weights, assigning a light server's link to a heavy server can
multiply its cost by the ratio of their weights. We therefore build the heavy path first
and bound the cost of the requests it leaves for the light server.

Fix $V\ge1$. A \emph{walker} is a pair of paths $u,h\colon[n]\to X$,
one light and one heavy, with $\cost(u,h)=\len(u)+V\len(h)$, where
$\len(f)=\sum_{t<n}d(f(t),f(t+1))$. It serves $\sigma_t$ if $u(t)=\sigma_t$ or
$h(t)=\sigma_t$, and otherwise \emph{misses} it. Both paths start freely, so $\FS_V(\sigma)$ is the
least cost of a walker serving every~request.

\begin{theorem}[Weighted splicing]\label{thm:WS}
On any metric space, if fewer than $M/8$ of $M\ge1$ walkers miss each request, then
$\FS_V(\sigma)\le14\sum_{a=1}^M\cost(u_a,h_a)$.
\end{theorem}
\begin{proof}
We can restrict the metric to all requests and walker positions, a finite set. Ignore the
trivial cases of empty input or no misses. Write $\gamma$ for the maximum number of misses
at a time, $r=2\gamma+1$, and $\Lambda[s,t]$ for the total distance travelled by the
walkers' heavy servers from $s$ to $t$, with $\Lambda=\Lambda[1,n]$.
Since $M>8\gamma$, $\lceil M/2\rceil\ge4\gamma+1$.

We impose a local condition on the heavy path. We first show that \emph{any}
path satisfying this condition leaves a set of requests that the light server
can cover cheaply. We then construct a short path satisfying the condition.

\paragraph{Where the heavy server may stay.}
At each time, let $x$ be the request, $P_a$ the position of heavy server $a$, and $b$ the
number of heavies at $x$. Restrict only the current position $z$ of the new heavy path $h$.
If $b>M/2$, require $z=x$ and call this time \emph{pinned}. If $b<r$, allow any $z$.
For $r\le b\le M/2$, put $N=\{a:P_a\ne x\}$. Let $\zeta$ be the least radius of a closed
ball containing all but at most $2\gamma$ of the servers in $N$, counted with multiplicity.
This minimum exists by finiteness, and the ball contains at least
$|N|-2\gamma\ge r$ such servers. Allow $z=x$ or any $z$ at distance at most $3\zeta$ from at least $r$
servers in $N$.

\paragraph{Paying for the light server.}
For any allowed path $h$, let $u$ visit in order the requests that $h$ does not serve,
resting between visits. Consider two consecutive such requests $p=\sigma_s$, $q=\sigma_t$.
If some walker coordinate goes from $p$ to $q$ in this interval, it pays for $d(p,q)$.
Otherwise, among the at least $M-2\gamma$ walkers serving both, each switches serving
coordinate. Split them into $A$ using the heavy at $p$ and $B$ using it at $q$.
Neither group exceeds $M/2$, since a larger group would pin $h$ to an endpoint,
serving it. Each group therefore has size at least $\lceil M/2\rceil-2\gamma\ge r$.
Thus neither request is pinned, and $h(s)\ne p$, $h(t)\ne q$.

At $s$ all of $B$ lie outside $p$, and at most $2\gamma$ heavy servers outside $p$
are absent from $B$. Hence the ball about $q$ of radius $\Lambda_B$, the total heavy
distance of $B$ over this interval, witnesses $\zeta_s\le\Lambda_B$. One of the $r$
servers certifying $h(s)$ belongs to $B$, so $d(h(s),q)\le3\zeta_s+\Lambda_B\le4\Lambda_B$.
Symmetrically $d(h(t),p)\le4\Lambda_A$. Since the groups are disjoint,
$d(p,q)\le d(h(s),h(t))+4\Lambda[s,t]$. The intervals have disjoint steps, so in all
\[
 \len(u)\le\sum_a\len(u_a)+4\Lambda+\len(h).
\]

\paragraph{Building the heavy path.}
Let $\Phi_t(z)$ be the distance to the $r$-th nearest heavy server at time $t$.
For fixed $z$ it increases by at most $\Lambda[t-1,t]$ in a step, by reusing
the previous $r$ nearest servers. At an unpinned time $t$, keep the old position $z$
if allowed. Otherwise we find an allowed $z'$ with
\[
 d(z,z')+2\Phi_t(z')\le2\Phi_t(z).
\]
Indeed, if $d(z,x)\le\Phi_t(z)$, move to the request $x$.
Here $\Phi_t(x)=0$ since $b\ge r$. Otherwise, all $r$ nearest servers
lie in $N$, so $\Phi_t(z)>3\zeta$ by the failure of the test. Move to the centre $y$
of a minimum ball, which is allowed and satisfies $\Phi_t(y)\le\zeta$. At least one of the $r$
nearest servers lies in the ball, since it omits only $2\gamma$. Thus
$d(z,y)+2\Phi_t(y)\le\Phi_t(z)+3\zeta<2\Phi_t(z)$.

Starting at zero potential, summing the step inequalities charges at most twice the
heavy distance to any run of unpinned steps, in either time direction.
At pins the prescribed position has zero potential. Extend backwards before the first
pin and forwards after the last. Between consecutive pins $s<t$ extend forwards up
to $t-1$, then jump to the prescribed point. The two strict majorities share a server,
so their points are at distance at most $\Lambda[s,t]$. The jump thus costs at most
$2\Lambda[s,t]+\Lambda[s,t]$, giving $5\Lambda[s,t]$ in total. With no pin, start at the
first request holding at least $r$ heavy servers, stay there throughout the preceding
unrestricted prefix and extend forwards. If none exists, use a constant path. Thus
$\len(h)\le5\Lambda$, and
\[
 \cost(u,h)\le\sum_a\len(u_a)+(9+5V)\Lambda
 \le14\sum_a\cost(u_a,h_a).\qedhere
\]
\end{proof}

The bound in \cref{thm:WS} is uniform over $V\ge1$. We now let $V$ vary.
\begin{proposition}\label{prop:sharpWS}
If exactly one eighth of the walkers miss each request, no constant factor works uniformly
over $V$ and four-point subsets of the line.
\end{proposition}
\begin{proof}
For an integer $N\ge2$, take $X=\{0,1,N,N+1\}$ and $V=N^2$. Use two phases of $N$ blocks
each. Each block alternates its active pair for $2V$ requests. In phase one the pairs
alternate between $(0,N)$ and $(1,N)$, and in phase two between $(0,N)$ and $(0,N+1)$.
Place eight heavy servers on the four points in order with multiplicities $(2,2,4,0)$
in phase one and $(4,0,2,2)$ in phase two. In each block, six heavies occupy active
points. Put their lights opposite them and the two remaining lights one per active
point. Exactly one walker misses each request. Four heavies move one unit at the phase
change, so the total cost is at most $4V+8(2N-1)(N+1)\le22N^2$.

Even on the whole line, shortcutting each server to its assigned requests lets us
restrict to the four points. A covering walker pays at least $V(N-1)$ if its heavy visits both
$\{0,1\}$ and $\{N,N+1\}$. If its heavy is confined to the first pair, it must visit the alternating
active points $0,1,\ldots$ in successive blocks of phase one, paying at least $V(N-1)$,
or leave a whole block to the light at cost at least $(2V-1)(N-1)$. Phase two is
symmetric. The ratio is therefore unbounded.

For any integer $\gamma\ge1$, take $\gamma$ copies of the eight walkers and retain
any $1\le M\le8\gamma$ of them. At most $\gamma$ miss each request and their total
cost is at most $22\gamma N^2$, while a covering walker pays at least $N^2(N-1)$.
Together with \cref{thm:WS} this gives the exact threshold $8\gamma+1$.
\end{proof}

%% file: outer.tex
\subsection{Choosing the walkers for three servers}\label{sec:three}

To apply \cref{thm:WS}, divide all weights by $w_1$, preserving the ratio. The light server $L$ has weight $1$, and
the heavy servers $H_2,H_3$ have weights $1\le W_2\le W_3$. Write $O=(O_L,O_2,O_3)$.

\begin{lemma}\label{lem:splice3}
For $21$ pairwise strictly $\sigma$-independent states $s_a$,
$\FS_{W_2}(\sigma)\le14\sum_a\fw_\sigma(s_a)$.
\end{lemma}
\begin{proof}
Take optimal free-start solutions ending at the given states. At each time in each solution,
choose one serving label. Write $D$ for the sum of their costs and $D(s,t)$ for the sum of their
weighted movements from time $s$ to time $t$. Call times $s<t$ a \emph{conflict} if
$d(\sigma_s,\sigma_t)>D(s,t)$, so that every solution must use different labels at the two times.
Let $E$ consist of all endpoints of conflicts.

If nine solutions use $L$ at one common time and $H_j$ at another, they are pairwise separated
in the remaining coordinate by \cref{lem:sep}. Dropping that coordinate leaves at most one miss at each time.
Reduce the retained heavy weight to $W_2$ and apply \cref{thm:WS}, since $1<9/8$.
Otherwise, at each time in $E$ at most $16$ solutions use $L$. Indeed, at a conflicting partner
they must use $H_2$ or $H_3$, at most eight of each.

On $E$, put $s\prec t$ if $s<t$ and $W_2d(\sigma_s,\sigma_t)\le D(s,t)$.
This is a strict partial order by additivity and the triangle inequality. Conflicts are incomparable.
Suppose three times are pairwise incomparable. No solution can use the same heavy twice there.
If two of the times conflict, a solution using a heavy at the third must therefore use all three
labels. There are two choices of heavy at the third time and two orders for the remaining labels.
Two solutions with the same permutation
would meet in every coordinate, so at least $21-4=17$ use $L$ at the third time, which is impossible.

In fact, no incomparable triple $x<z<y$ exists. By the preceding argument, it would contain no conflict.
Choose a conflicting partner $u$ of $z$. If $x<u<y$, transitivity makes $u$ incomparable with
$x$ or $y$. If $u<x$, then $u,x$ conflict, since otherwise the two nonconflicting pairs $u,x$
and $x,z$ would imply $d(\sigma_u,\sigma_z)\le D(u,z)$. The case $u>y$ is symmetric.
Each case gives an incomparable triple containing a conflict.

By Dilworth's theorem \cite{Dil50}, $E$ splits into at most two chains. Give one to the heavy server
and all other times to the light. Each consecutive heavy link costs at most $D(s,t)$.
Each light link has the same bound, since its endpoints belong to the second chain or one
lies outside $E$. The intervals have disjoint steps for each server, so the total is at most
$2D$. Empty chains cost nothing.
\end{proof}

%% file: bypass.tex
\section{Two coordinates and the bypass bit}\label{sec:bypass}

We need an online rule for deciding when the light server should take over
from the two heavy servers between anchors. The two heavy servers occupy
\emph{slots}, and a bit records whether the light server is available to serve the
current request. We solve this auxiliary problem by running three algorithms,
one on each pair of coordinates among the two slots and the bit. A projected
request can name just one coordinate, so we first handle this case.

\begin{lemma}[Two-coordinate splicing]\label{lem:pointsplice}
At each of a sequence of times let at most one point be named in each of two coordinates.
Suppose three paths each serve every such time in a named coordinate, and each pair of
paths is separated in some coordinate. Then one fixed coordinate is named throughout,
and the length of its requested points in order is at most the sum of the three paths'
lengths in that coordinate.
\end{lemma}
\begin{proof}
Colour the three pairs by a separating coordinate. Two pairs have the same colour $i$.
Let $T$ be their common path and $j$ the other coordinate. If $T$ always serves in $j$,
shortcut it. Otherwise, the other two paths must both serve in $j$ when $T$ fails to do so.
They meet there and hence are separated in $i$. Now at least two paths serve in $j$ at
each time, so each successive pair of times shares a witness, whose movement pays for the link.
The charged intervals are disjoint in steps.
\end{proof}

\begin{theorem}[One-sided requests]\label{thm:G11}
For any two metric spaces, with each request naming one point in either or both
coordinates, there is a deterministic strictly $\rho$-competitive online algorithm
using only revealed points, where $\rho=\RSS(4,3)=44{,}800$.
\end{theorem}
\begin{proof}
Adapt \Bal{} of Sitters and Stougie \cite[Sec.~5.3]{Sit04}. If the request is unserved, move a
named coordinate minimising its cumulative travel \emph{including} the proposed move,
breaking ties by index. For any coordinate $j$ named throughout, write $F_j$ for
the length of its requested points and $P_j$ for that length including travel from
its initial point. Each coordinate travels at most $P_j$. Indeed, the proposed total
for $j$ is at most $P_j$ by shortcutting, so the same holds at the last move of
either~coordinate.

Given three pairwise strictly independent endpoints, apply
\cref{lem:sep,lem:pointsplice} to their optimal free-start paths. This gives $j$
with $F_j\le\sum_a\fw_\sigma(s_a)$. If an optimum from $O$ serves in $j$ even once,
then $P_j\le\OPT+2F_j$ by going via that visit to the first point. Otherwise, it
serves entirely in the other coordinate $i$, giving $P_i\le\OPT$. Thus
$\Bal\le2\OPT+4F_j$. Applying \cref{thm:SS,lem:revealed} with $c=4$ and $m=3$ gives $\Online(\Bal)$.
\end{proof}

The cost of making the light server available depends on the gap between
anchors, so we represent each gap by a separate leaf of a star. Entering that
leaf pays for access to the light server, and a reset ends the gap.

\begin{definition}[Bypass system $\Tsys$]\label{def:bypass}
The slots have metrics $(X,u\,d)$ and $(X,v\,d)$ with $u,v>0$. The bit moves on a
star with centre $0$ and leaf $1_g$ at distance $b_g>0$ for each gap $g\ge0$.
A reset $B_g$ requires the bit at $0$. An A-request $A_K(y,g)$ requires the bit
at $1_g$ or a slot in $\emptyset\ne K\subseteq\{1,2\}$ at $y$. The set $K$ may
vary at each request. Admissible inputs have the form
$B_0 A(\cdot,0)^* B_1 A(\cdot,1)^*\cdots B_G A(\cdot,G)^*$, with any number of
A-requests per gap. Write $\mathcal A$ for all consecutive segments of such inputs.
\end{definition}

\begin{theorem}\label{thm:bypass}
On $\mathcal A$ there is a deterministic strictly $R_\Tsys$-competitive online algorithm
$\mathrm{ALG}_\Tsys$ from every start, where
$R_\Tsys=\RSS(48\rho,3)=17{,}203{,}212{,}800$.
It uses $b_g$ only once a request names $1_g$ or if the bit starts there.
\end{theorem}
\begin{proof}
Only the starting leaf, if any, and leaves named by A-requests so far reveal
their prices. A reset $B_g$ reveals no price.
Let $\beta$ be the minimum free-start cost using the bit and one fixed slot of our choice.
If there is no reset, $\beta=0$ since the bit can stay at the unique gap's leaf
(the empty input is trivial). Otherwise, a gap is \emph{marked} by a bit path if the path
visits $1_g$ at an A-request of that gap. A marking path pays at least $b_g$ for
each adjacent reset, one on entry and one on exit when both are present.
Indeed, the bit goes from the centre to that leaf or back on each such leg.
The steps of different gaps are disjoint, and even a partial gap has at least one
adjacent reset.

\emph{Splicing.} We claim $\beta\le\sum_{a=1}^3\fw_\sigma(s_a)$ for three pairwise
strictly independent endpoints. With a reset, the three optimal free-start paths
all meet in the bit, so each pair is separated in a slot by \cref{lem:sep}.
Use the leaf throughout every gap marked by any of them and the centre elsewhere.
Start the bit at its first prescribed position. Staying at a leaf costs nothing.
This free bit costs at most the sum of their bit lengths, charging one marking path
per gap. At the remaining A-requests, all three paths serve in the slots. Apply
\cref{lem:pointsplice} there to pay for one fixed slot. An empty
subsequence needs no movement.

\emph{Candidates.} Start each projected algorithm at the projection of $O$.
For $i=1,2$, run \cref{thm:G11} on slot $i$ and the bit, holding the other slot
fixed and projecting every request onto this pair. A third candidate runs it on
both slots for all A-requests. It keeps the initial bit until the first reset,
then moves it to $0$ and leaves it there. All projections are valid since every A-request names the bit
and at least one slot.

Let $Y$ be optimal from $O$, of cost $D$. We show that some candidate costs at most
$\rho(D+2\beta)$. Without a reset, if $Y$ ever uses the leaf, moving only the bit there
serves all requests at cost at most $D$ in either slot-bit projection.
Otherwise, $Y$'s two slots suffice.

With a reset, let $F$ attain $\beta$ using slot $i$ and the bit. If $Y,F$ meet in
slot $i$ when $F$ serves there and not by the bit, they meet in both retained coordinates, possibly at
different times, since their bits coincide at the reset. Moving from $O$ in these
coordinates to the start of $F$ costs at most $D+\beta$ by routing each coordinate
via its meeting, and following $F$ then costs $\beta$.

Otherwise, copy the other slot and the bit of $Y$, leaving all unmarked gaps unchanged. In each gap marked by $F$, put the bit
at the leaf for all A-requests. If neither the copied slot nor $Y$'s bit serves
an A-request at $y$, then $Y$'s slot $i$ is eligible and at $y$. Hence $F$ must
use the bit or we would have a meeting. This serves the projection. After the first reset, the
modified gaps cost at most $F$'s bit travel there. In a marked initial partial gap,
the trip from the initial bit to the leaf and then to the centre costs at most
the original trip to the centre plus $2b_g$, and $F$ pays at least $b_g$ to exit.
Thus the projected path costs at most $D+2\beta$, proving the candidate bound.

By \cref{lem:combiner} with $N=3$, the combined cost is at most $24\rho(D+2\beta)$.
Splicing and \cref{thm:SS} with $(48\rho,3)$ give the result. The projections and
combiner use only revealed points and distances. By \cref{lem:revealed}, so does
the transformed algorithm, which proves the claim about $b_g$.
\end{proof}

%% file: anchors.tex
\section{From the bypass system to three servers}\label{sec:anchored}

We resume the normalisation $1\le W_2\le W_3$ of \cref{sec:three}.
The free-start benchmark $\FS_{W_2}$ can place its server of weight $W_2$ near $O_3$.
Reaching it from $O_2$ can cost more than the budget, and copying its moves
with $H_3$ can cost a factor of $W_3/W_2$ more. We therefore first solve a restricted
problem in which the heavy servers serve disjoint regions, and we use this
restriction when the budget forces the two heavy servers to stay far apart.

\begin{definition}\label{def:sided}
In $\Psys(S_2,S_3)$ the heavy servers may move anywhere, but $H_j$ serves only in $S_j$.
The request at $y$ is $(\{y\},\{y\}\cap S_2,\{y\}\cap S_3)$. We use either disjoint
\emph{sides} $S_2,S_3$ or $S_2=S_3=X$, the~unrestricted problem.
\end{definition}

Fix a start $O$ and a budget $B>0$. Put $Z_L=\Ball(O_L,B)$ and $Z_j=\Ball(O_j,B/W_j)$ for
$j=2,3$. Call requests in $(Z_2\cap S_2)\cup(Z_3\cap S_3)$ A-requests, and write
$\sigma_A$ for their subsequence. Call all other requests \emph{anchors}. In a solution of cost at most $B$, each server stays in its own ball, so $L$ must serve~every anchor.

\begin{proposition}[Anchored candidate]\label{prop:APC}
In either problem a deterministic online candidate serves every input and, if the optimum
from $O$ is at most $B$, costs at most $C_{\mathrm A}(B+\FL_1(\sigma_A))$, where
$C_{\mathrm A}=1+8R_\Tsys$.
\end{proposition}
\begin{proof}
Number the anchors $x_1,x_2,\ldots$ and put $x_0=O_L$. Gap $g$ consists of the A-requests
after $x_g$ and before the next anchor or the end. Run the algorithm of \cref{thm:bypass} from $(O_2,O_3,0)$
with slot weights $W_2,W_3$. Feed it a reset $B_g$ at $x_g$ for $g\ge1$ and
$A_{K(y)}(y,g)$ at each request $y$ of gap $g$, where $K(y)=\{j-1:y\in S_j\}$. Prepending
$B_0$ makes this input admissible. At the first request $y_g$ of a nonempty gap reveal
$b_g=d(x_g,y_g)+B\mathbf1_{\{g=0\}}$. This is positive since an actual anchor cannot be
an A-request. Empty gaps need no leaf cost and can be assigned any positive value.

The heavies follow the slots. The light visits each anchor and, within a gap, moves to
the current request whenever the bit is at $1_g$ after processing it. Otherwise the light
stays put and an eligible slot serves the request. Hence all decisions are online.

Write $F=\FL_1(\sigma_A)$ and let $\lambda_g$ be the length of the A-request sequence in
gap $g$, so $\sum_g\lambda_g\le F$. Fix a solution from $O$ of cost $\ell+\eta\le B$, with light
cost $\ell$ and total heavy cost $\eta$. The direct route through the anchors costs at
most $\ell$. In any gap where the bit reaches $1_g$, a detour from $x_g$ through the light's
chosen subsequence and back costs at most $2(b_g+\lambda_g)$ by shortcutting the route
through the whole gap and back. The bit starts each gap at the centre, so its cost
covers the sum of $b_g$ over these gaps. Including the slots, our cost is at most
$\ell+2F+2R_\Tsys\OPT_\Tsys$.

To bound $\OPT_\Tsys$, copy the fixed solution's heavies into the slots. Use the leaf for an
entire gap if some request $z_g$ there is served only by the light, returning to the
centre at each reset. For those gaps, $b_g\le d(x_g,z_g)+\lambda_g+B\mathbf1_{\{g=0\}}$,
and the distances $d(x_g,z_g)$ sum to at most $\ell$ by disjointness in time. Hence
$\OPT_\Tsys\le\eta+2(\ell+F+B)\le4B+2F$, and substitution proves the claim.
\end{proof}

\subsection{A shared choice of candidates}\label{sec:SU}
For a pair of labels $i,j$, let $P_{ij}$ run the algorithm of \cref{thm:G11} from their initial positions
on every request, ignoring the third label. It retains each label's weight and service
restriction and dies if neither label is eligible. A further candidate $Q$ sends $L$ to
every request in $Z_L$ and runs the same two-coordinate algorithm on the heavies for
requests outside $Z_L$, dying on an ineligible request there. Under the budget promise,
$Q$ survives and its heavies cost at most $\rho B$, since the optimum's light cannot
leave $Z_L$.

\begin{lemma}\label{lem:sharedpair}
Suppose the optimum costs at most $B$ and a free-start solution $(u,h)$ using $L,H_j$
costs $\beta$. Suppose every A-request eligible for $H_j$ lies within $3B/W_j$ of $O_j$.
Then one of $Q,P_{Lj}$ and the anchored candidate survives and costs at most
$C_{\mathrm A}(B+\beta)$.
\end{lemma}
\begin{proof}
If $u$ avoids $Z_L$, then $h$ covers all requests in $Z_L$, so the light of $Q$ pays
at most $B$ to reach the first of them and at most $\beta$ thereafter. If $h$ avoids
$\Ball(O_j,3B/W_j)$, then $u$ covers every A-request, so $F=\FL_1(\sigma_A)\le\beta$
and \cref{prop:APC} applies. Otherwise, both paths meet their indicated balls, possibly
at different times. Reaching their starting points costs at most $4B+\beta$ by going
via the two visits and retracing each path. Following them then costs $\beta$, so
$P_{Lj}$ costs at most $\rho(4B+2\beta)$. In all cases use $C_{\mathrm A}\ge4\rho$.
\end{proof}

\subsection{Disjoint sides}\label{sec:sided}
Now suppose $S_2\cap S_3=\emptyset$. Let $\beta_\Psys$ be the least free-start cost
of serving the sequence with any fixed pair of labels, retaining their weights and
restrictions. It is finite since $L$ alone suffices, and superadditive by restricting
the same pair to each segment.

\input{sidecover}

\begin{theorem}\label{thm:sided}
For disjoint sides $\Psys$ has a deterministic strictly $R_\Psys$-competitive algorithm,
where $R_\Psys=\RSS(320C_{\mathrm A},5)$.
\end{theorem}
\begin{proof}
Combine the anchored candidate, $Q,P_{L2},P_{L3},P_{23}$ in that order. Consider a phase
with optimum at most $B$, and take a pair attaining $\beta=\beta_\Psys$. If it uses $L$,
\cref{lem:sharedpair} applies because every A-request eligible for $H_j$ lies in $Z_j$.
For the pair of heavies, if both benchmark paths meet their own balls, reaching
their starts and following them costs at most $2B+2\beta$, so $P_{23}$ costs at most
$\rho(2B+2\beta)$. Otherwise, some benchmark $H_j$ avoids $Z_j$, and no request lies in
$Z_j\cap S_j$, since only this benchmark label could serve it. Thus the optimum can
dispense with $H_j$, and the remaining pair candidate costs at most $\rho B$.

Hence one candidate survives at cost at most $C_{\mathrm A}(B+\beta)$. By
\cref{lem:combiner} with $N=5$, the phase costs at most $40C_{\mathrm A}(B+\beta)$.
\Cref{lem:doubling} then gives a start-up bound
$C_{\mathrm A}(320\OPT_\Psys+80\beta_\Psys)$ on the full input. By
\cref{sd:lem:splice} and $2\cdot80\le320$, \cref{thm:SS} gives the claimed ratio.
\end{proof}

\subsection{Unrestricted servers}\label{sec:threeproof}
\begin{proof}[Proof of \cref{thm:three}]
Use doubling with benchmark $\FS_{W_2}$. Consider a phase with optimum at most $B$,
and write $\beta=\FS_{W_2}$ for this phase. If $d(O_2,O_3)>B/W_2+B/W_3$, then
$Z_2,Z_3$ are disjoint. Run \cref{thm:sided} with these balls as sides. The phase
optimum respects them, so the cost is at most $R_\Psys B$.

Otherwise, $Z_2\cup Z_3\subseteq\Ball(O_2,3B/W_2)$ since $W_2\le W_3$. Combine
the anchored candidate, $Q$ and $P_{L2}$ in that order with $S_2=S_3=X$. By
\cref{lem:sharedpair,lem:combiner}, the cost is at most
$24C_{\mathrm A}(B+\beta)$.

Since $R_\Psys\ge24C_{\mathrm A}$, both cases cost at most $R_\Psys B+24C_{\mathrm A}\beta$.
Thus \cref{lem:doubling} gives $8R_\Psys\OPT+48C_{\mathrm A}\FS_{W_2}$. By
\cref{lem:splice3,thm:SS}, using $14\cdot48C_{\mathrm A}\le8R_\Psys$, the final ratio satisfies
\[
 R=\RSS(8R_\Psys,21)<185\cdot22^2\cdot2^{20}(2+10R_\Psys)<2^{102},
\]
where $R_\Psys=4{,}013{,}165{,}482{,}013{,}305{,}800$.
\end{proof}

%% file: sidecover.tex
\begin{lemma}\label{sd:lem:splice}
For five pairwise strictly $\sigma$-independent states of this system,
$\beta_\Psys(\sigma)\le2\sum_a\fw_\sigma(s_a)$.
\end{lemma}
\begin{proof}
Use the assignments, costs $D,D(s,t)$ and conflicts of \cref{lem:splice3}.
If three solutions agree on one serving label at one time and a different one at another,
discard their third coordinate. It is pairwise separated, so at most one of the three
uses it at any time. Since at most two labels are eligible, a retained label has a strict
majority at every time. Assign that label the request. Two successive assignments to
the same label share a witnessing solution, whose movement in that coordinate pays for
the link. Summing disjoint intervals separately for each coordinate costs at~most~$D$.

Otherwise, at most two solutions use $L$ at either endpoint of a conflict. Those using $L$
there must use the same heavy at the other endpoint by disjointness. Each endpoint thus
has a heavy majority. The majorities intersect, so the heavies differ. Give $H_2$ every conflict endpoint in $S_2$, using the same majority
argument to pay at most $D$, and give $L$ all remaining times. They contain no conflict, so their consecutive links cost at most another $D$.
\end{proof}